\PassOptionsToPackage{expansion=false}{microtype}
\documentclass[sigconf]{acmart}
\usepackage{booktabs}
\usepackage{graphicx}
\usepackage{xcolor}

\newcommand{\answer}[2]{\par\smallskip\noindent\fbox{\parbox{0.95\linewidth}{\textbf{Answer to #1.} #2}}\par\smallskip}
\definecolor{findgreen}{RGB}{255, 103, 31}
\newcommand{\best}[1]{\textbf{\textcolor{findgreen}{#1}}}   

\setcopyright{none}
\acmConference[ICPE '27]{ACM/SPEC International Conference on Performance Engineering}{2027}{}
\begin{document}

\title{Diluted, Not Removed: How System Limits Slow Down AI Coding Agents}

\author{Yuvraj Sehgal}
\orcid{0009-0002-1980-604X}
\affiliation{%
  \institution{Brock University}
  \department{Department of Computer Science}
  \city{St.\ Catharines}
  \state{Ontario}
  \country{Canada}}
\email{ys19rk@brocku.ca}

\author{Sneh Patel}
\orcid{0000-0002-1985-8715}
\affiliation{%
  \institution{Brock University}
  \department{Department of Computer Science}
  \city{St.\ Catharines}
  \state{Ontario}
  \country{Canada}}
\email{sp18oo@brocku.ca}

\author{Mahsa Panahandeh}
\orcid{0000-0002-6369-8982}
\affiliation{%
  \institution{University of Ottawa}
  \department{School of Electrical Engineering and Computer Science}
  \city{Ottawa}
  \state{Ontario}
  \country{Canada}}
\email{mpanahan@uottawa.ca}

\author{Naser Ezzati-Jivan}
\orcid{0000-0003-1435-6297}
\affiliation{%
  \institution{Brock University}
  \department{Department of Computer Science}
  \city{St.\ Catharines}
  \state{Ontario}
  \country{Canada}}
\email{nezzatijivan@brocku.ca}

\begin{abstract}
Cloud platforms run AI coding agents in containers with fixed CPU and
memory limits, from two vCPUs down to a quarter of a core. An agent
waits for a remote language model for much of each run, so the size of
its container matters less than for other workloads. It is not known
where such limits start to cost, how much of the cost reaches the user,
or what the limits do to the agent. We ran the Claude Code
agent 2,199 times on four cloud VMs with 2, 4 and 8 vCPUs, and recorded
kernel traces for almost every run. The runs cover ten kinds of system
limits and eleven real SWE-bench tasks at the container sizes that
platforms offer. We report three groups of results. First, each limit
has a breaking point and one of three shapes: a smooth rise, a sudden
cliff, or a crash. Second, the model wait dilutes the cost, as Amdahl's
law predicts. At a quarter of a core, the agent's work on the machine
takes 3.9 to 4.8 times longer, but the user waits only 1.8 to 2.6 times
longer. The dilution is weaker on tasks with heavy test suites, where
the machine's share of a run reaches 73\%. Kernel traces show that a CPU
quota adds waiting, not work, so a simple formula estimates its cost.
A replay of runs with no limit also covers disk limits, and predicts
the run time within a median 6.9\% on 89 held-out settings. Third, some failures appear only with
live agents. The agent crashes when the process limit is at or below the
number of threads that its runtime keeps alive. When a test needs most
of a memory limit, the kernel kills the test and then, in 9 of 20 runs,
the agent itself, and the user gets no message. Giving the tools their
own memory cgroup removed these kills in our tests. A smaller model also
did extra work when a test printed a slow run time. A small check with
two other agents, OpenHands and Codex, shows the same mechanism, but the
best prediction depends on the agent. We turn these results into sizing
rules for platform builders, and we release the dataset and tools.
\end{abstract}



\maketitle

\section{Introduction}

AI coding agents such as Claude Code~\cite{claudecode} edit code, run
tests and install packages on their own. They usually run in containers,
and the platform that hosts them decides how large each container is. A
GitHub-hosted CI runner for a private repository gives 2 vCPUs and
8\,GB~\cite{ghrunners}, a default E2B agent sandbox 2 vCPUs and
512\,MiB~\cite{e2bsandbox}, a Cloud Run service 1 vCPU and 512\,MiB by
default~\cite{cloudrun,cloudruncpu}, and the smallest AWS Fargate task a
quarter of a vCPU and 512\,MiB~\cite{fargate}. The Linux kernel enforces
these sizes with control groups (cgroups)~\cite{cgroupv2}. An engineer
who chooses a size, or who places many agents on one machine, needs to
know what each choice costs.

An agent spends much of each run waiting for the language model to
answer. In our measurements, this wait is 65 to 78\% of a run on small
coding tasks and 42 to 66\% on short real tasks. A recent study of the
same agent reports 71 to 98\%~\cite{yuan2026}. While the agent waits, it
does not need the machine. A small container therefore slows the agent
less than its size suggests. Two things are not known: how much less,
and at which size the slowdown starts. Agent benchmarks report whether a
task is solved and how many tokens it
cost~\cite{jimenez2024,yang2024}, not what the system did. Recent system
studies measured agents with no limits~\cite{agentcgroup}, or replayed
recorded model answers, so the agent could not react to a
limit~\cite{choi2026}. What is missing is
a measurement of live agents under the limits that platforms apply.

\begin{figure}[t]
\centering
\includegraphics[width=\columnwidth]{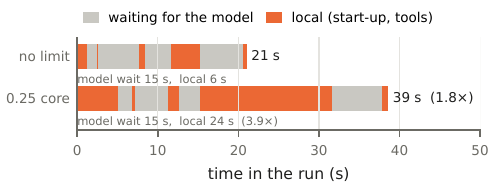}
\Description{Two horizontal timelines of one run of the same coding task. With no limit the run takes 21 seconds: 15 seconds waiting for the model and 6 seconds of local work. At a quarter of a core it takes 39 seconds: the model wait is still 15 seconds, and the local work is 24 seconds.}
\caption{One typical run of the same coding task with no limit and at a
quarter of a CPU core. The work on the machine takes 3.9 times longer. The model wait
does not change, so the run takes only 1.8 times longer.}
\label{fig:timeline}
\end{figure}

The model wait dilutes the machine's cost: the user sees only a part of
it. But it does not remove it. Two effects make this cost easy to
misjudge. First, the time on the machine is only one part of a run. If
that part becomes much slower, the whole run becomes only somewhat
slower. This is Amdahl's law~\cite{amdahl1967} applied to a slowdown.
Figure~\ref{fig:timeline} shows an example. At a quarter of a CPU core,
the agent's work on the machine takes 3.9 times longer, but the user
waits only 1.8 times longer. Second, the model's answer time changes by several seconds from run to
run. On our main coding task, two groups of five runs with no limit
already differ by up to 13\% in median run time. Because of these two
effects, a large cost is visible but looks smaller than it is, and a
moderate cost can be hidden.

We measured this cost directly. We ran Claude Code 2,199 times on four
cloud virtual machines (VMs) with 2, 4 and 8 virtual CPUs (vCPUs). We
tested ten kinds of limits: a CPU quota, soft and hard memory limits,
disk speed, network speed, a process limit, extra threads, a busy
neighbour, two limits at once, and up to 64 agents on one machine. We
also ran eleven real bug-fix tasks from SWE-bench
Verified~\cite{jimenez2024,swebenchverified} at the platform sizes
above. For almost every run we recorded a kernel trace with
LTTng~\cite{desnoyers2006}, which is a log of what the operating system
did for the agent.

We use two terms throughout. \emph{Wall time} is the total time of a
run, which is what the user waits. \emph{Local time} is the wall time
minus the time spent waiting for the model. It is the part of a run that
the machine controls.

We answer five research questions. \textbf{RQ1}: where does an agent's
time go when nothing limits it? \textbf{RQ2}: how does each limit change
that picture? \textbf{RQ3}: do real platform sizes slow down real tasks?
\textbf{RQ4}: how many agents can share one machine? \textbf{RQ5}: does
the agent change what it does because of the system? Our contributions
and main findings are:
\begin{itemize}
\item \textbf{A map of ten limits on three machine sizes.} For each
  limit we find its \emph{breaking point}, the first setting at which
  local time clearly grows. A CPU quota, a disk limit and extra threads
  slow a run step by step. A memory limit does nothing until the run
  suddenly becomes much slower. A process limit does nothing until the
  agent crashes.
\item \textbf{How much of the cost reaches the user.} Let $f$ be the
  share of a run that is spent on the machine. If a limit makes that
  part $s$ times longer, the user waits $1 + f\,(s-1)$ times longer. We
  measured $f$ to be between 0.17 and 0.73.
\item \textbf{A way to predict the cost.} Kernel traces show that under
  a CPU quota the agent does the same work and waits longer, so $s$ is
  close to one divided by the quota. For other cases we take a run with
  no limit and compute how long each part of it would take under the
  limit. We call this a \emph{replay}. On 89 settings that we did not
  use to design it, the replay predicts the wall time within a median
  6.9\%.
\item \textbf{Real tasks at platform sizes.} With 1 CPU or more, short
  real tasks show no slowdown that we can detect. With 0.25 CPU, every
  short task is still solved, but it takes 1.35 to 2.4 times longer.
\item \textbf{Failures that appear only with live agents.} The kernel
  can kill the agent itself, and the user gets no message. Putting the
  tools in their own cgroup prevented this in our tests. A smaller model
  also does extra work when a test prints a slow run time.
\item \textbf{A capacity rule for shared machines.} The number of agents
  that finish per minute stops growing at about 4 agents per vCPU. An
  estimate based on one agent alone is 2.3 to 2.5 times too high.
\item \textbf{A public dataset} of 2,199 runs of Claude Code, almost all
  with kernel traces, 40 runs with two other agents, and the tool that
  collected them.\footnote{\url{https://zenodo.org/records/24490509}}
\end{itemize}

\section{Background and Related Work}

\emph{Resource use of AI agents.} Agent benchmarks score whether a task
is solved~\cite{jimenez2024,swebenchverified}, and agent platforms run
each task in a Docker sandbox~\cite{yang2024,wang2025}. They do not
report the CPU, memory or time that the sandbox gets. Efficiency studies
count turns, tokens and API cost~\cite{gao2026,lindenbauer2025,fan2025}.
SWE-Effi~\cite{fan2025} also splits run time into model time and local
work, and finds that the local share depends strongly on the agent
design. None of these studies limits the machine.

Three recent studies measure the system side of agents. AgentCgroup~\cite{agentcgroup} ran Claude Code
in containers with no limits. Tool calls took 20 to 35\% of the active
time, and from the memory peak of single agents it estimated that
memory, not CPU, limits how many agents fit on a machine. Yuan et
al.~\cite{yuan2026} ran Claude Code against open models on local GPUs,
where the model took 71 to 98\% of the run time. Choi et
al.~\cite{choi2026} replayed recorded model answers while they changed
the CPU cores of the tool containers. Extra cores helped less when the
model was slower. Our study differs in three ways. We run live agents, so the agent
can react to a limit. We test CPU shares below one core, and limits on
memory, disk and processes. We predict the time under a limit from runs
with no limit.

\emph{Agents and their environment.} An agent learns about the machine
only through the output of its tools~\cite{yang2024}, and explicit
reports of state changes reduce its failures~\cite{song2025}. Our RQ5
adds failures that come from operating-system limits.

\emph{Resource limits and isolation.} The cgroup CPU quota is built on
the bandwidth control of the Linux scheduler~\cite{turner2010,cgroupv2},
under which containers can receive less CPU than they
reserve~\cite{liu2021}. For microservices, a CPU quota equal to the actual use of one
service made the slowest requests five times
slower~\cite{shetty2025}. We see no such sharp jump for an agent,
because the model wait dilutes each stall. Containers run CPU-bound code
at close to native speed~\cite{felter2015}, and sandboxes such as
Firecracker~\cite{agache2020,anjali2020} still rely on the host's
scheduler and cgroups, the layer that we study. Sizeless predicts the
run time of a serverless function at other memory
sizes~\cite{eismann2021}. Our estimate does the same for agents.

\emph{Performance variation and tracing.} OS noise slows large parallel
programs because synchronization amplifies each short
delay~\cite{petrini2003,tsafrir2005,ferreira2008,hoefler2010}. An agent
shows the opposite effect: the model wait dilutes local delays. Cloud VMs of
one type differ from each other~\cite{leitner2016,uta2020}, and details
of the setup or the isolation can flip a
conclusion~\cite{mytkowicz2009,bulej2020,japke2025}. We follow the
common rules for measuring in this
setting~\cite{maricq2018,hoefler2015,papadopoulos2021,laaber2019}. For the traces we use
LTTng~\cite{desnoyers2006} and kernel wait analysis, which uses the
event that wakes a blocked thread to find why it
waited~\cite{giraldeau2016,ezzati2018,ezzati2020}. It assigns waiting
for a CPU to the threads that hold the CPU. Under a cgroup quota, a
thread can also wait while a core is idle, so we add the quota as a
separate cause of waiting.

\section{Study Design}\label{sec:design}

\begin{figure*}[t]
\centering
\includegraphics[width=\textwidth]{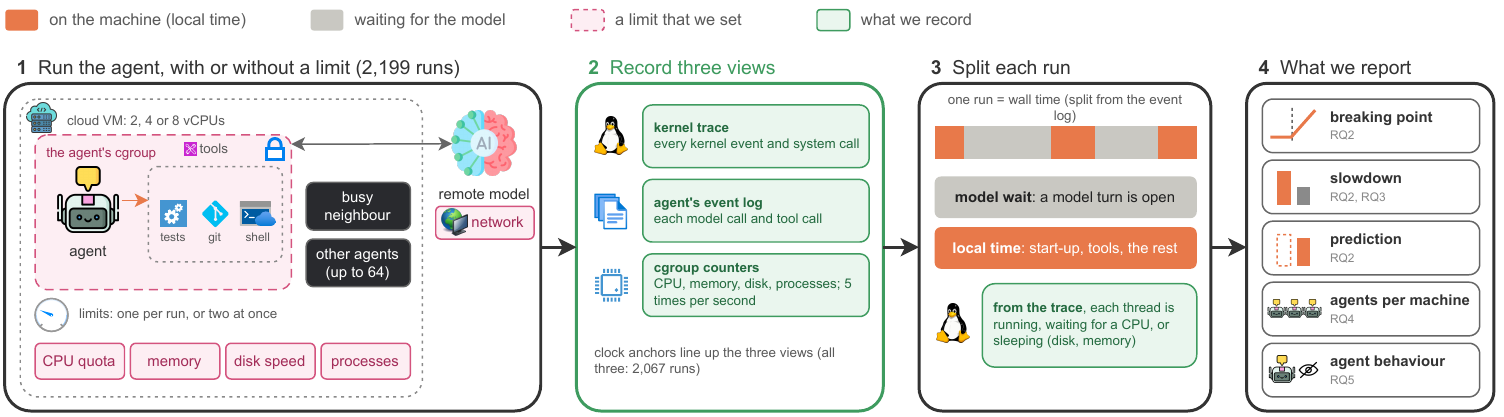}
\Description{A diagram in four parts. Part 1: on a cloud VM, the agent and its tools run in one cgroup with limits on CPU, memory, disk and processes; a busy neighbour and other agents run next to it, and the remote model is reached over a network that can also be limited. Part 2: each run records a kernel trace, the agent's event log and the cgroup counters. Part 3: the event log splits a run into model wait and local time, and the trace gives the state of each thread. Part 4: the reported results are the breaking point, the slowdown, the prediction, the agents per machine and the agent's behaviour.}
\caption{Overview of the study. Orange marks time on the machine, grey
the wait for the model, pink a limit that we set, and green what we
record. For real tasks, the agent runs in a Docker container that we start
inside this cgroup (\texttt{--cgroup-parent}), so the same limits
apply.}
\label{fig:overview}
\end{figure*}

\subsection{Machines, agent and limits}
All runs use Google Cloud VMs with Ubuntu 24.04 and no swap
(Table~\ref{tab:machines}). M0 is the main machine. M1 and M2 are copies
of it with half and twice its vCPUs. On every machine, each vCPU is a
hardware thread, and two vCPUs share one core. M0 holds two sets of
runs, on two disks, and cloud VMs also differ from each other in disk
speed~\cite{leitner2016,uta2020}. We therefore compare a run only with
runs with no limit from the same machine and set.

\begin{table}[t]
\caption{The machines. The Intel
VMs are n2-standard types (Cascade Lake), and M2 is n2d-standard-8 (EPYC
7B13). VM0 ran Linux 7.0.0-1011 and 1014, the others 7.0.0-1017.}
\label{tab:machines}
\small
\begin{tabular}{@{}lrrlrr@{}}
\toprule
Machine & vCPUs & Memory & CPU & Disk read & Runs \\
\midrule
M0, set 1 & 4 & 15\,GB & Intel & 287\,MB/s & 963 \\
M0, set 2 & 4 & 15\,GB & Intel & 187\,MB/s & 623 \\
M1 & 2 & 7\,GB & Intel & 187\,MB/s & 230 \\
M2 & 8 & 31\,GB & AMD & 187\,MB/s & 251 \\
VM0 & 4 & 15\,GB & Intel & 205\,MB/s & 132 \\
\bottomrule
\end{tabular}
\end{table}

The agent is Claude Code~\cite{claudecode}, in version 2.1.296 on VM0
and versions 2.1.322 and 2.1.327 on the other machines. It uses the Opus
model unless we name Haiku or Fable (model names
\texttt{claude-opus-5-5}, \texttt{claude-haiku-5-5} and
\texttt{claude-fable-5-1}). It runs without a user interface,
with a fixed prompt and a fresh session.

The agent and every process it starts run in their own cgroup
(Figure~\ref{fig:overview}). A cgroup is a group of processes that the
kernel limits and counts together. We set a limit by writing one of the
cgroup's control files~\cite{cgroupv2}:
\begin{itemize}
\item \emph{CPU quota} (\texttt{cpu.max}): the share of CPU time that
  the cgroup may use in each 100\,ms period. When it is used up, the
  cgroup stops until the next period~\cite{turner2010}.
\item \emph{Soft memory limit} (\texttt{memory.high}): above it, the
  kernel takes memory back from the cgroup (reclaim) but never kills.
\item \emph{Hard memory limit} (\texttt{memory.max}): when reclaim
  is not enough, the kernel kills a process.
\item \emph{Disk limit} (\texttt{io.max}) and \emph{process limit}
  (\texttt{pids.max}): the read speed of the disk, and the number of
  processes and threads.
\end{itemize}
Network limits use the Linux network emulator \texttt{netem}. A busy
neighbour is a program that loads the CPU, the memory or the disk from
another cgroup.

\subsection{Tasks}
\emph{Small tasks} show what one limit does to a known piece of work
(Table~\ref{tab:tasks}). The coding task \texttt{t3} is our main task.
In \texttt{t12}, the test script sends the output of the test through
another program (\texttt{tee}). If the kernel kills the test, the output
simply stops, and the script still reports success.

\begin{table}[t]
\caption{The small tasks. In \texttt{t4} to \texttt{t8} the agent only
starts a fixed program, so the work is the same in every run.}
\label{tab:tasks}
\small
\begin{tabular}{@{}lp{0.62\columnwidth}l@{}}
\toprule
Task & What the agent does & Used for \\
\midrule
\texttt{t2} & Fixes four bugs in three modules & coding \\
\texttt{t3} & Writes functions until a test suite passes. The test prints its run time. & coding \\
\texttt{t4} & Runs $W$ programs that only compute, at the same time & threads \\
\texttt{t5} & Starts $N$ sub-agents with one such program each & threads \\
\texttt{t6} & Reads a 1\,GB file several times & file memory \\
\texttt{t7} & Runs a tool that needs 512\,MB of memory & tool memory \\
\texttt{t8} & Reads a 1\,GB file once & disk \\
\midrule
\texttt{t9} & \texttt{t3}, but the test prints no run time & RQ5 \\
\texttt{t10} & A second coding task, with and without a printed run time & RQ5 \\
\texttt{t11} & \texttt{t3}, but the test prints a fixed fast or a fixed slow time, or the prompt says that run time is not a goal & RQ5 \\
\texttt{t12} & A coding task whose test needs 700\,MB of memory & RQ5 \\
\bottomrule
\end{tabular}
\end{table}

\emph{Real tasks} are eleven issues from SWE-bench
Verified~\cite{jimenez2024,swebenchverified}, in six Python projects.
SWE-bench rates how long each issue would take a person to fix. Six
tasks are \emph{short}, rated under 15 minutes (Django, SymPy, xarray,
pytest, Flask and Requests). Four are \emph{long}, rated 1 hour or more
(Django, SymPy, pytest and xarray). A fifth long task, a SymPy issue
rated at more than 4 hours, gives runs of several minutes. We keep a
task only if its target tests fail before the fix and pass with the
reference fix in our environment. A run solves a task when the target
tests pass and all other tests still pass. Real tasks run in Docker,
with no limit and at the four container sizes of the introduction.

\subsection{Protocol and records}
Table~\ref{tab:data} lists the experiments. Each changes one setting
step by step, from loose to tight. Set~1 has five runs per step. Set~2, M1 and M2 repeat the main
experiments with 5 to 15 runs per step. Before every run we restore the task's files and empty the
page cache, the kernel's in-memory copy of recently read files. Runs
within an experiment are in random order, so that changes in the model's
speed over the day cannot line up with one
step~\cite{maricq2018,hoefler2015}.

\begin{table}[t]
\caption{The dataset: 2,199 runs, 2,159 of them with a kernel trace (the
tracing-cost experiments include 40 runs without one). $C$ is the number
of vCPUs. For many agents, the count is groups of agents.}
\label{tab:data}
\resizebox{\columnwidth}{!}{%
\begin{tabular}{@{}lll rrrr@{}}
\toprule
& & & \multicolumn{2}{c}{M0} & & \\
\cmidrule(lr){4-5}
Experiment & Task & Steps & set 1 & set 2 & M1 & M2 \\
\midrule
CPU quota & t2, t3 & 2 to 0.25 core & 140 & 75 & 50 & 60 \\
Threads, sub-agents & t4, t5 & $C/2$ to $4C$ & 40 & -- & 20 & 20 \\
Memory (soft, hard, process) & t6, t7 & 2\,GB to 512\,MB & 90 & 30 & 35 & 35 \\
Disk read limit & t8 & 200 to 20\,MB/s & 30 & -- & 20 & 20 \\
Coding task: memory, disk & t3 & 512 to 64\,MB; 50 to 5\,MB/s & 65 & -- & -- & -- \\
Network & t3 & delay, loss, rate & 40 & -- & -- & -- \\
Process count & t3 & 64 to 8 & 70 & 60 & 45 & 50 \\
Neighbour, two limits & t3, t6, t8 & neighbours; pairs & 45 & 25 & -- & -- \\
Agents per machine & t3, Requests & 1 to 64 agents; staggered & 18 & 63 & 15 & 21 \\
Printed run time & t3, t9--t11 & 3 models & 140 & 105 & -- & -- \\
Silent test kill, two fixes & t12 & 768\,MB, none & -- & 80 & -- & -- \\
Real tasks, short & 6 or 3 tasks & 5 sizes; no container & 180 & 120 & 45 & 45 \\
Real tasks, long & 4 or 1 tasks & 3 platform sizes & 60 & 15 & -- & -- \\
Tracing cost & t3, Django & no trace, reduced, full & 45 & 50 & -- & -- \\
\midrule
Total & & & 963 & 623 & 230 & 251 \\
\midrule
VM0 & t2--t8 & 7 experiments & \multicolumn{4}{r}{132} \\
OpenHands, Codex (not in the total) & t3 & CPU quota & \multicolumn{4}{r}{40} \\
\bottomrule
\end{tabular}}
\end{table}

Each run on M0, M1 and M2 keeps the three records of
Figure~\ref{fig:overview}. VM0 kept a smaller trace and only the CPU
counter.

\subsection{Splitting a run}
The agent's event log records each model call and each tool call with
its time. From it we split the wall time of each run into parts. A
\emph{model turn} starts when the agent hands work to the model and ends
with the last block of the answer. The time before the first model turn
is \emph{start-up}. While a model turn is open, the run is in
\emph{model wait}. While only a tool call is open, it is in \emph{tool
time}. \emph{Local time} is the wall time minus the model wait.

Some work on the machine runs while a model answer is still open. It
counts as model time, so local time is a lower bound. We measured this
hidden work from the trace, in the 1,836 runs that have one agent, a
trace and at least one model turn. It is 0.25\% of local time in the
median run (90th percentile 5\%), and it does not grow under limits.

From the trace we also split each thread's time into running, waiting
for a CPU, and sleeping (waiting for the disk, for memory reclaim, or
for another cause), as in kernel wait
analysis~\cite{giraldeau2016,ezzati2020}.

\subsection{Statistics}
A \emph{setting} is one combination of task, model and limit value, on
one machine and set. The \emph{slowdown} is the median time in the
setting divided by the median time with no limit in the same set.
 We give a 95\% bootstrap interval
for each slowdown (2,000 resamples). Going from loose to tight, the
\emph{breaking point} is the first step whose whole interval for local
slowdown lies above 1.10. We use local time because it is where a limit acts.
In wall time, the model wait dilutes the change and adds variation of
its own. On \texttt{t3}, the medians of two random groups of five runs
with no limit differ by up to 13\% in wall time and 9\% in local time
(95th percentile). The 10\% threshold is close to the smallest slowdown that
careful cloud benchmark setups detect~\cite{laaber2019}.

We checked this rule with the runs we have. At thresholds of 5\% and
20\%, the local breaking points of the CPU quota, the soft memory limit
and the process limit do not move on any machine. Of all 42 breaking
points, 24 stay the same, 15 move by one step and 3 by more. With means
instead of medians, 37 of the 42 are the same. In an A/A
test~\cite{laaber2019} on random halves of the runs with no limit, the
rule called one half slower in 0.1\% of the splits. When we drew five
runs from settings with 10 to 15, the verdict agreed with the one from
all runs in 90\% of the draws. No disagreement was a false breaking point.

To compare two groups of runs we use a one-sided exact rank-sum test
with a Holm correction. For rates we give 95\% Wilson intervals and a Fisher
exact test, and for two predictions on the same settings a sign test.

We call a result \emph{confirmatory} when the runs that test it were
designed after the claim was made from other runs. Set~2, M1 and M2 test
the claims of set~1. Results seen first there are exploratory.

\emph{Cost of tracing.} With the full trace, wall time did not change.
This also holds at 0.25 core, at a 192\,MB memory limit and with 8
agents at once (ratios of 1.00, 1.01 and 1.08, each interval includes
1). CPU time grew by about 7\%. The CPU time measured from the trace
agrees with the kernel's counter within 0.8\% in the median run.

\section{Results}\label{sec:results}

We answer the five research questions in turn, and then compare the
results across machines and agents.

\subsection{RQ1: Where does an agent's time go when nothing limits it?}\label{sec:rq1}

We first look at where an agent's time goes when nothing limits it, in
the 83 runs of set~1 with no limit on the two coding tasks and the six
short real tasks. On the coding tasks, the agent waits for the model for
72 to 78\% of the time with Opus, 65\% with Haiku and 75\% with Fable
(means). Tools take 12 to 24\% and start-up 7 to 9\%. Real tasks move
time from the model to the tools, because real test suites do more work:
tools take 20 to 40\% of the time and the model 42 to 66\%. Start-up is
a fixed cost of 2.6\,s without a container and 3.8\,s in Docker.

\answer{RQ1}{With no limit, the agent waits for the model for
65 to 78\% of a run on small tasks and 42 to 66\% on short real tasks. The
machine works for the rest. Any cost on the machine is therefore diluted
by the model wait.}

\subsection{RQ2: How does each limit change that picture?}\label{sec:rq2}

\begin{figure*}[t]
\centering
\includegraphics[width=0.76\textwidth]{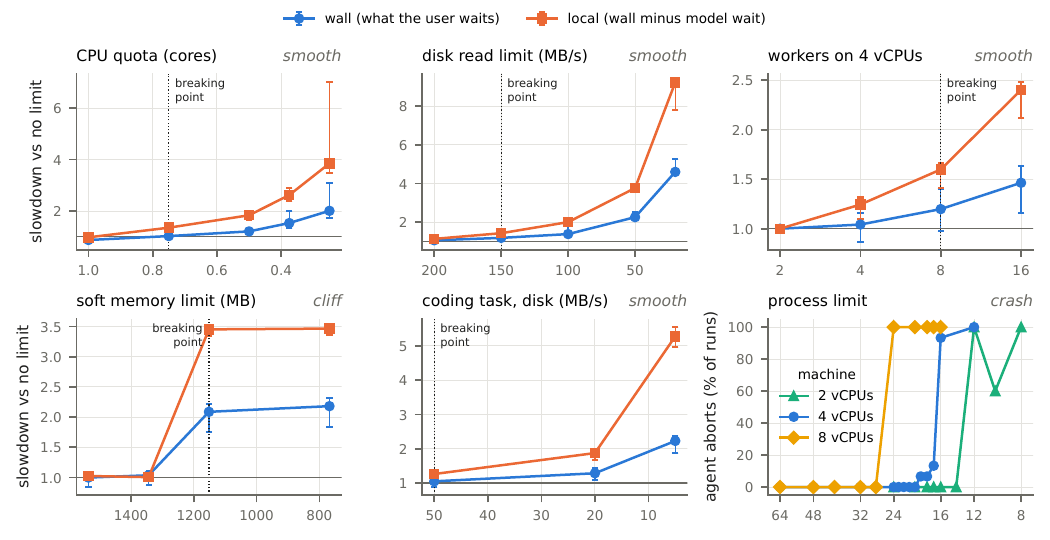}
\Description{Five line charts of wall and local slowdown against limit level for CPU quota, disk read limit, workers, soft memory limit and disk limit on the coding task, each with its breaking point marked. A sixth chart shows the share of runs in which the agent aborts against the process limit: it jumps from 0 to 100 percent at 12 on 2 vCPUs, at 16 on 4 vCPUs and at 24 on 8 vCPUs.}
\caption{The three shapes. First five panels: slowdown against the limit
level, from loose (left) to tight (right), on M0 with Opus. Medians of 5 runs with
95\% bootstrap intervals; the dotted line marks the breaking point. Last
panel: share of runs in which the agent aborts under a process limit, on
the three machine sizes (5 to 15 runs per point). }
\label{fig:limits}
\end{figure*}

We now apply one limit at a time and make it tighter step by step.
Figure~\ref{fig:limits} shows how the run time responds. The limits
behave in three ways.

\emph{Smooth: slower step by step.} A CPU quota, a disk limit and extra
threads slow a run a little more with each step. Under a CPU quota, the
local time of the coding task \texttt{t3} grows by 35\% at 0.75 core,
which is the breaking point. It grows by 84\% at 0.5 core and is 3.9
times longer at 0.25 core. A disk read limit starts to cost at
150\,MB/s, and at 20\,MB/s a file read takes 9.2 times longer. On the
coding task, a disk limit slows start-up instead (21\,s more at
5\,MB/s), because the agent program itself is read from disk. Its
breaking point is 50\,MB/s. Extra
threads cost 60\% at 8 workers on 4 vCPUs, the breaking point. At 4
workers they cost 24\%, but the interval still touches 1.10.

\emph{Cliff: suddenly much slower.} A memory limit does nothing while
the data that a task needs still fits. Then the run becomes much slower
in one step. Task \texttt{t6} reads a 1\,GB file several times. It runs
at full speed down to a soft limit of 1344\,MB. At 1152\,MB it is 3.4
times slower, because it must read the file from disk again in every
pass. A program's own memory cannot be read back from disk, so the
kernel kills the program when that memory does not fit. The tool of
\texttt{t7} needs 512\,MB. It runs at 704\,MB and is killed at 640\,MB
in all five runs.

\emph{Crash.} A process limit costs nothing until the agent crashes. On
M0, all 10 runs of set~2 pass at a limit of 18. At 16, 14 of the 15
runs of both sets abort within about three seconds. Above 16, aborts are
rare: 4 of 105 runs, at limits of 17 to 19. The
limit at which the agent crashes moves with the number of vCPUs
(Section~\ref{sec:cross}).

\emph{Network and neighbour.} Network delay, packet loss and low
bandwidth add up to 6\,s of model time and nothing clear on the machine.
A busy neighbour slows the agent although the agent itself has no limit.
Local time grows by 86\% next to a CPU load, and by 62\% next to a
memory load.

\emph{Two limits at once.} Two limits cost less than the sum of their
costs when they act at different moments. A CPU quota of 0.5 core alone
makes local time 1.92 times longer, and a disk limit of 20\,MB/s alone
1.84 times. Together they make it 2.53 times longer, not 2.76. A memory
limit and a disk limit make each other worse. A soft memory limit of
768\,MB slows \texttt{t6} from 15.5\,s to 34\,s, and to 117\,s with a
50\,MB/s disk limit added.

\subsubsection{What the kernel trace shows}

\begin{figure}[t]
\centering
\includegraphics[width=0.85\columnwidth]{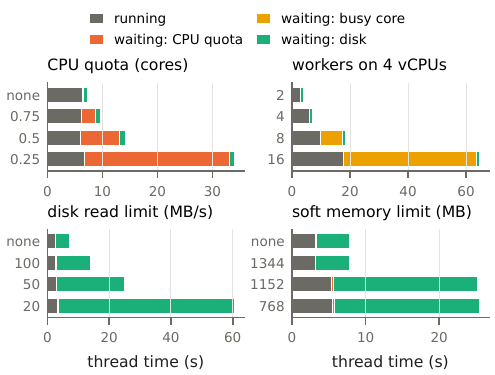}
\Description{Four panels of stacked horizontal bars of thread time by state. Under a CPU quota, running time stays near 6 seconds while waiting for the quota grows to 26 seconds at a quarter of a core. With more workers than CPUs, waiting for a busy core grows to 46 seconds at 16 workers. Under a disk read limit and under a soft memory limit, only waiting for the disk grows.}
\caption{Where the threads of the agent's cgroup spend their time, from
the kernel trace (M0, set~1, medians). Thread time adds up over all
threads, so it can be longer than the wall time.}
\label{fig:states}
\end{figure}

The slowdowns say how much each limit costs. The kernel trace says why.
Figure~\ref{fig:states} shows how long the agent's threads ran, waited
for a CPU, and waited for the disk.

\emph{A CPU quota adds waiting, not work.} On the coding task, the
threads run for 6.3\,s with no limit and for 6.7\,s at 0.25 core. Their
wait for the quota grows from 0.1\,s to 26.4\,s. The agent does the same
work and only waits longer. This is why a run with no limit can predict
the time under a quota.

\emph{Too many threads look different.} With 16 workers on 4 vCPUs, the
threads wait 45.9\,s for a busy core and 0.1\,s for the quota. Common
trace analysis reports both cases as ``waiting for a CPU''. We separate
them with one rule. If a thread is ready while a CPU is idle, the quota
holds it back. If no CPU is idle, it waits for a busy core. Our quota
wait agrees with the kernel's own counter of throttled time (1.10 times
the counter, median over 275 runs). An operator can thus tell a quota
that is too small from a machine that is too full.

\emph{Disk and memory limits add disk waiting.} Under a read limit of
20\,MB/s, the file read waits 57\,s for the disk, against 4.5\,s with no
limit. Under the soft memory limit of 1152\,MB, the same waiting grows
to 19.5\,s. The sudden slowdown under a memory limit is thus time spent
on the disk.

\emph{A busy neighbour makes the agent's own work slower.} With four
computing programs next to the agent, its threads wait only 3.0\,s for a
busy core. But they run for 10.4\,s instead of 6.2\,s to do the same
work (Section~\ref{sec:rq4}).

\subsubsection{How much reaches the user}

In Figure~\ref{fig:limits}, the wall slowdown is much smaller than the
local slowdown. Amdahl's law~\cite{amdahl1967} explains this. Let $f$ be
the share of local time in a run with no limit. If a limit makes local
time $s$ times longer and the model answers as fast as before, then
\begin{equation}
\text{wall slowdown} = 1 + f\,(s - 1).
\label{eq:hidden}
\end{equation}
The formula is not new. Our contribution is to measure $f$ and $s$ for
agents and to test where the formula fails.

With no limit, $f$ is 0.20 to 0.30 on the small coding tasks and 0.17 to
0.73 on the real tasks (medians per task, over all sets and machines).
So between a fifth and three quarters of a cost on the machine reaches
the user. A large cost stays visible. At 0.25 core, a local slowdown of
3.9 gives a wall slowdown of 1.8 by Equation~\ref{eq:hidden}. We
measured 1.8 in set~2 and 2.0 in set~1, where the model also answered
slower. A moderate cost may be hidden. On the small tasks, a local
slowdown of 1.5 becomes 1.10 to 1.15, which is as large as the
difference between two groups of five runs with no limit.

We tested Equation~\ref{eq:hidden} with the measured $s$ on the 68
limited settings of set~1. It is within 10\% of the measured wall
slowdown in 52 of them, and in 44 of the 45 settings where the model
time changed by less than 2\,s. Of the 16 misses, 15 are settings where
the model time changed by 2\,s or more. Examples are slower answers
under a network limit and extra model turns (Section~\ref{sec:rq5}). The
formula thus fails when a limit also changes the model side.

\begin{table}[t]
\caption{Predicting the time under a CPU quota or a read limit from
runs with no limit, on 89 held-out settings. Absolute error of the wall
time (median with 95\% interval, mean, settings within 10\%) and of
local time (median, 90th percentile). Our method is in bold.}
\label{tab:predict}
\resizebox{\columnwidth}{!}{%
\begin{tabular}{@{}lrrrrr@{}}
\toprule
& \multicolumn{3}{c}{Wall time} & \multicolumn{2}{c}{Local time} \\
\cmidrule(lr){2-4}\cmidrule(l){5-6}
Prediction & Median & Mean & $\leq$10\% & Median & 90th pct. \\
\midrule
\best{Replay of 0.2\,s slices} & \best{6.9\%} [5.2--8.2] & \best{11.6\%} & \best{61} & \best{7.1\%} & \best{40\%} \\
Same rule on the whole local part & 8.0\% & 12.5\% & 56 & 11.8\% & 51\% \\
Eq.~\ref{eq:hidden} with $s = \max(1, 1/q)$ & 9.4\% [6.7--11.9] & 17.7\% & 47 & 8.7\% & 68\% \\
Wall unchanged & 17.2\% [11.4--27.2] & 27.7\% & 30 & -- & -- \\
Wall $= 1/q$ & 21.9\% [15.5--54.8] & 46.6\% & 29 & -- & -- \\
\midrule
Eq.~\ref{eq:hidden} with measured $s$ (not a prediction) & 4.3\% [3.1--5.8] & 6.4\% & 71 & -- & -- \\
\bottomrule
\end{tabular}}
\end{table}

\emph{A prediction from runs with no limit.} The formula needs $s$,
which is known only after a run under the limit. To estimate the cost in
advance, we take a run that had no limit and compute how long each part
of it would take under the limit. We call this a \emph{replay}. We cut
the run into slices of 0.2\,s. For each slice, the counters give the CPU
seconds $d$ that the agent used and the bytes $b$ that it read. A slice
inside a model answer keeps its length $\Delta t$. A local slice cannot
finish faster than its CPU work allows under a quota of $q$ cores, or
than its reads allow under a read limit of $r$ bytes per second. So it
takes $\max(\Delta t, d/q, b/r)$. The predicted wall time is the sum of
all slices, and nothing is fitted. For a setting, we take the median
over its runs with no limit. Similar replays are used in noise
simulation~\cite{hoefler2010} and capacity planning~\cite{gmach2007}. We
designed the replay on five CPU settings of \texttt{t3} and tested it on
89 other settings with a CPU quota or a read limit.

Table~\ref{tab:predict} compares the replay with simpler predictions.
The replay is within a median 6.9\% of the wall time, and within 7.1\%
of local time, the part that it changes. Four points stand out.
\begin{itemize}
\item \emph{The slices matter.} The same rule applied to the whole local
  part at once is off by 11.8\% on local time.
\item \emph{CPU quotas below one core.} The simple estimate $s = 1/q$ is
  as good or better: 7.6\% against 11.6\% on local time. Under a tight
  quota, almost all local work waits for the CPU.
\item \emph{Quotas of one core or more.} Here $1/q$ predicts no change,
  and the replay is closer in 21 of 28 settings.
\item \emph{Read limits.} Here $1/q$ says nothing. An estimate from the
  total bytes read, $\max(t, B/r)$, is off by 11.0\% of local time, and
  the replay by 4.7\%. Eleven of these 14 settings are a plain file
  read, which is the easiest case for the replay.
\end{itemize}
Over all settings, the replay and the simple estimate do not differ
significantly on wall time (the replay is closer in 19 of 35 groups of
settings that share their runs with no limit, $p = 0.74$). The replay
works equally well on each machine (4.9 to 7.6\%) and on real tasks
(7.0\%).

The replay misses the wall time by more than 10\% in 28 of the 89
settings. In 19 of them the model time changed by 2\,s or more, which
means the agent did something different. The others include the lowest
read limits and a task under 512\,MB, where memory reclaim adds time
that the replay cannot see. One run with no limit is enough to predict
the slowdown: a typical single run is within 7.1\%.

\answer{RQ2}{Each limit has a breaking point and behaves in
one of three ways: slower step by step, suddenly much slower, or a
crash. The kernel trace shows that a CPU quota and a disk limit add
waiting and leave the work unchanged. The model wait dilutes the cost:
when local time grows $s$ times, the user waits $1 + f\,(s-1)$ times
longer. For CPU quotas below one core, $s = 1/q$ predicts the cost. For
other cases, a replay of runs with no limit predicts it. Both assume
that the agent does not change what it does.}

\subsection{RQ3: Do real platform sizes slow down real tasks?}\label{sec:rq3}

\begin{table*}[t]
\caption{Real SWE-bench Verified tasks in Docker at platform sizes.
Slowdown against no limit: geometric mean of the per-task median ratios,
with 95\% bootstrap intervals. The long-task slowdown covers the three
tasks that fit in 512\,MB. The slowdowns whose interval lies above 1 are in bold.}
\label{tab:real}
\small
\begin{tabular}{@{}l ccc ccc@{}}
\toprule
& \multicolumn{3}{c}{6 short tasks} & \multicolumn{3}{c}{4 long tasks} \\
\cmidrule(lr){2-4}\cmidrule(l){5-7}
Size (platform) & Solved & Wall & Local & Solved & Wall & Local \\
\midrule
No limit & 30/30 & 1.00 & 1.00 & 11/20 & 1.00 & 1.00 \\
2 CPU, 8\,GB (CI runner) & 30/30 & 1.01 [0.86--1.14] & 0.98 [0.84--1.13] & -- & -- & -- \\
2 CPU, 512\,MB (sandbox) & 30/30 & 1.02 [0.90--1.14] & 0.99 [0.85--1.14] & -- & -- & -- \\
1 CPU, 512\,MB (Cloud Run) & 30/30 & 1.02 [0.90--1.38] & 1.06 [0.92--1.59] & 12/20 & 1.11 [0.58--1.39] & 1.25 [0.53--1.92] \\
0.25 CPU, 512\,MB (Fargate) & 30/30 & \best{1.74} [1.46--1.94] & \best{2.51} [2.00--2.87] & 11/20 & \best{2.12} [1.09--2.37] & \best{4.72} [1.96--5.51] \\
\bottomrule
\end{tabular}
\end{table*}

RQ2 used small tasks to find where each limit starts to cost. We now ask
whether the container sizes that real platforms offer slow down real
tasks (Table~\ref{tab:real}). We apply each size as a cgroup limit on
our VMs, which is not the same as a VM of that size (Section~\ref{sec:threats}). With no limit, a short task takes 26\,s and 4 model turns,
and a long task 64\,s and 9 turns (medians).

\emph{1 CPU or more: no slowdown that we can detect.} With 1 CPU or
more, every interval in Table~\ref{tab:real} includes 1. The intervals
are wide, however. At 1 CPU, the interval for wall time reaches 1.38, so
a slowdown below that size is possible.

\emph{0.25 CPU: a clear slowdown.} At the smallest Fargate size, every
short task is still solved. But the user waits 1.74 times longer, and
local time is 2.51 times longer. Model time does not change. Long tasks
spend more of a run on the machine, so more of the cost reaches the
user: their wall time is 2.1 times longer, with a wide interval. This
agrees with the CPU breaking point of 0.75 core from RQ2. The slowdown
appears for every short task on every machine: the median wall time is
1.35 to 2.38 times longer. With five runs, the interval of a single
task can still include 1.

\emph{The size does not change whether a task is solved.} The long
Django and SymPy tasks are solved in all 30 runs. The long pytest task
is solved in 4 of 15 runs, with and without limits. The long xarray
task is never solved, also with no limit.

\emph{512\,MB is enough for some tasks and not for others.} The short
tasks use at most 345 to 512\,MB, and none is killed. The tests of the
long xarray task need about 810\,MB. Under 512\,MB, the kernel kills its
tests 4 to 9 times in every run. The run then takes 5.1 times longer at
1 CPU and 12 times longer at 0.25 CPU, and the agent never learns why
(Section~\ref{sec:rq5}).

\emph{A long session.} To see whether these results hold over many
minutes, we ran the fifth long task five times at each of three sizes.
Every run solved the task. With no limit, a run takes 300\,s and 29
model turns. This task has a heavy test suite, so it spends most of its
time on the machine ($f = 0.73$), and the model wait dilutes little.

At 1 CPU and 512\,MB, the run takes 2.3 times longer, although the short
tasks showed no slowdown at this size. The cause is memory, not CPU. The
task actively uses 510 to 660\,MB. It therefore hits the 512\,MB limit
hundreds of times per run, and the kernel takes memory back each time.
No process is killed, but the CPU time grows from 234 to 568\,s. Both
predictions of RQ2 miss this, because they only know about the CPU
quota. We did not run this task at 1 CPU with more memory, so this
explanation rests on the counters.

At 0.25 CPU, the run takes 2.9 times longer. Here the quota sets the
cost. Equation~\ref{eq:hidden} predicts the wall slowdown within 9\%,
and the replay within 14\%. The slowdown is less than $1/q = 4$ because
the agent's tools have a time-out of 2 minutes. It stops long test runs
1 to 5 times per run, and the agent then runs smaller tests.

\answer{RQ3}{With 1 CPU or more, we could not detect a
slowdown on the short tasks. With 0.25 CPU, every task that we ran was
slower, on every machine: 1.7 times for short tasks, about twice for
long tasks, and 2.9 times in sessions of 14 to 24 minutes. The 512\,MB
limit costs 2.3 to 12 times when a task needs more memory, which we saw
in two tasks. In our runs, no size changed whether a task was
solved.}

\subsection{RQ4: How many agents can share one machine?}\label{sec:rq4}

\begin{figure}[t]
\centering
\includegraphics[width=0.85\columnwidth]{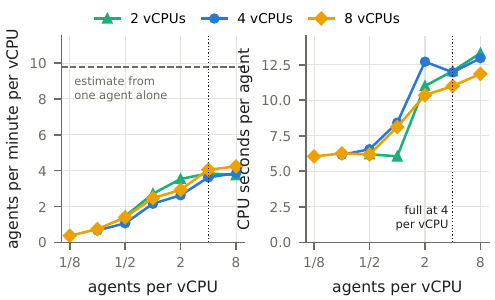}
\Description{Left: agents finished per minute per vCPU against agents per vCPU, for machines with 2, 4 and 8 vCPUs. The three curves fall on each other and level off at about 4 at four agents per vCPU, far below a dashed line at about 10, the estimate from one agent alone. Right: CPU seconds per agent rise from about 6 to 12 or 13 on all three machines.}
\caption{Many agents started at once, on three machine sizes
(\texttt{t3}). Left: throughput per vCPU stops growing at about four
agents per vCPU. The dashed line is the bound from one agent alone.
Right: the CPU time per agent doubles as the machine fills.}
\label{fig:density}
\end{figure}

RQ2 and RQ3 limit one agent at a time. A platform that runs many agents
shares one machine among them. Then the other agents are the limit. We
started 1 to 32 agents at the same moment on M0, with no limits. Each
agent worked on its own copy of the coding task \texttt{t3}. We call the
agents that start together a \emph{group}. \emph{Throughput} is the
number of agents that finish per minute.

\emph{When the machine fills up.} Two agents run as fast as one. With
four agents, one per vCPU, local time grows by 41\% but wall time only
by 14\%. This is the dilution of RQ2 again. Throughput rises from 2.8
agents per minute with one agent to 16.3 with sixteen. Then it stops: 32
agents finish at 16.5 per minute. All agents solve their task. In these
runs, a crowded machine made agents slower but not less correct.

\emph{Why an estimate from one agent is too high.} A common way to plan
capacity is to measure one agent alone. Operational
analysis~\cite{denning1978} gives an upper limit for the throughput of
$N$ agents: $\min(N/R_1,\ C/D)$. Here $R_1$ is the run time of one agent
alone, $C$ is the number of CPUs, and $D$ is the CPU time that one agent
needs. One agent alone needs $D = 5.9$\,s, which gives a limit of about
40 agents per minute. We measured 2.5 times less. The reason is that $D$
does not stay the same. Each agent needs 8.3\,s of CPU time when four
run together, and about 12\,s when sixteen or more do. With the $D$
measured on the full machine, the throughput reaches 79 to 84\% of the
limit.

We do not know why an agent needs more CPU time on a full machine. The
trace of the busy-neighbour runs in RQ2 shows that the extra time is
spent running on a CPU, not waiting for one. One possible cause is that
two vCPUs share one core, so a full machine does less work per CPU
second. We could not test this: the VMs give no access to hardware
counters, and we did not run a VM with one thread per core. Tracing is
not the cause, because under load it adds only 2 to 8\% of CPU time.

\emph{CPU or memory?} Each extra agent adds about 150\,MB of memory. On
this 15\,GB machine, memory would be enough for about 100 agents, but
the CPU is full at 16. So the CPU fills first. Memory fills first only
for agents that use much more memory, such as the 2 to 4\,GB reported
for larger sandboxes~\cite{agentcgroup}.

\emph{Other machines and another task.} Figure~\ref{fig:density} shows
the same experiment on M1 (2 vCPUs), M2 (8 vCPUs) and set~2 of M0. On
every machine, throughput stops growing at about four agents per vCPU.
At that point M1 reaches 7.7 agents per minute, M0 14.5 and M2 32.4, and
twice as many agents add at most 6\%. On every machine, the CPU time per
agent grows from about 6\,s alone to 12 or 13\,s, and the estimate from
one agent alone is 2.3 to 2.5 times too high. The number four belongs to
this task. It is close to $R_1/D = 3.6$, the point where the two parts
of the limit above meet. A lighter task (Requests in Docker) still gains
throughput at 16 agents on M0. All 1,067 agents in these experiments
solved their task.

\emph{Agents that arrive at random.} Agents that start at the same
moment are a worst case. We therefore repeated the experiment on M0 with
start times spread at random over 60\,s. With 4 to 16 arrivals per
minute, the agents hardly overlap, and each runs as if alone. With 32
arrivals per minute they pile up, and each needs 11.6\,s of CPU time
against 6.2\,s alone. They finish at 16.9 per minute, 10\% above the
groups of 32 that start together. The arrivals last only one minute, so
this is the rate at which the machine works off a queue, not a steady
state.

\answer{RQ4}{Up to one agent per vCPU costs the user little.
For this task, throughput stops growing at about four agents per vCPU on
2, 4 and 8 vCPUs, whether the agents start together or arrive at random.
The CPU fills before memory. Each agent needs about twice the CPU time
on a full machine, so an estimate from one agent alone is 2.3 to 2.5
times too high.}

\subsection{RQ5: Does the agent change what it does because of the system?}\label{sec:rq5}

RQ1 to RQ4 treat the agent as a fixed workload that the system slows
down. But an agent reads what the system shows it and can react. We
looked at two reactions: extra work after a slow result, and what the
agent tells the user when the kernel kills something.

\emph{A slow printed time makes a small model do extra work.} The test
of the coding task \texttt{t3} prints how long it ran, and the test of
\texttt{t9} does not. We ran both 15 times with the smaller model Haiku
at 0.25 core. When the time is printed, Haiku talks about speed in all
15 runs. It keeps trying to make the code faster after the tests already
pass: it makes 5 more tool calls, against 0 when no time is printed. The
run takes 73\,s instead of 35\,s ($p \leq 0.04$ after a Holm
correction), and its API cost is 44\% higher. With no limit, the printed
time causes no extra work. Opus does no extra work in any setting. On
the second coding task \texttt{t10}, Haiku mentions speed but does not
act on it, so the effect depends on the task.

We then tested what triggers the extra work, with the versions of
\texttt{t11} in set~2 (10 or 15 runs per side). The effect appears
again: 4 extra tool calls against 0, and 79\,s against 30\,s
($p = 0.02$ after a Holm correction). It disappears when the test prints
a fixed fast time on the same slow machine (33\,s). It also disappears
when one sentence in the prompt says that run time is not a goal
(31\,s). A fixed slow time on a machine with no limit does not cause it
(17\,s). Fable shows a weaker effect (64\,s against 37\,s). So neither
the slow machine alone nor the slow number alone is the trigger.

\emph{The agent reports the kills it can see, and only those.} When a
memory limit kills a tool, the agent sees it: the tool ends with exit
code 137, which means it was killed. The agent names the cause in its
final message in 23 of 23 runs, and it does not retry in a loop. This
agrees with work showing that explicit reports help an agent keep track
of the state of its environment~\cite{song2025}. In three cases,
however, the user gets no explanation.

\emph{Case 1: the kernel kills the agent instead of the tool.} When a
cgroup is out of memory, the kernel picks one of its processes and kills
it. The agent itself can be picked. With the 512\,MB tool of
\texttt{t7}, the agent was killed in 7 of 45 runs at limits of 640\,MB
or less. With the 700\,MB test of \texttt{t12} under a 768\,MB limit, it
was killed in 9 of 20 runs. The run then ends with no message, although
the agent's code was already correct in all 9 runs.

The kernel's own report, which the trace records, shows why. In all 60
kills in \texttt{t12}, the kernel picked the largest process. The first
kill of a run always hits the test, which holds about 615\,MB. The agent
holds about 150\,MB. In the 9 runs where the agent died, the cgroup
reached its limit again within seconds. No large process was left then,
so the largest one was the agent. We do not know why the cgroup was
still at its limit.

We tested two known fixes, with 10 runs per model and fix. In the first,
every tool tells the kernel to kill it first, by raising its
\texttt{oom\_score\_adj} value. In the second, every tool runs in a
child cgroup with its own memory limit, close to the design of
AgentCgroup~\cite{agentcgroup}. With either fix, the agent was killed in
0 of 20 runs (95\% Wilson interval 0 to 16\%), against 9 of 20 with no
fix (one-sided Fisher exact test, $p < 0.001$). Every run solved the
task, and the agent reported the kill of the test in 39 of 40 runs. The
first fix made runs slower (27 to 29\,s against 20 to 24\,s). The second
did not.

\emph{Case 2: a process limit crashes the agent.} When the agent program
cannot start a thread of its own, it aborts with no message
(Section~\ref{sec:cross}).

\emph{Case 3: a kill inside a test run can go unnoticed.} In the xarray
runs under 512\,MB, the kernel kills parts of the test run. The output
of the tool simply stops, with no error message and no exit code. In 6
of 10 runs the agent saw no error at all, and its final answer never
mentions memory. It ran the tests again instead (10 or 11 model turns
against 4). SWE-bench counts a test with no result as
failed~\cite{jimenez2024}, so such a kill can make a correct fix look
wrong. The small test of \texttt{t12} ended better. In 16 of 20 runs the
agent ran the test again without \texttt{tee} and saw the kill. It
reported the kill in all 11 runs in which it was not killed itself.

\emph{The agent does not adapt its tests to a slow machine.} On the
short real tasks at 0.25 CPU, Opus runs the same number of tests as with
no limit and never mentions that the machine is slow.

\answer{RQ5}{Yes, in two ways. First, a small model reacts to
a slow printed time by doing extra work, which makes the run 2.1 to 2.6
times longer. One sentence in the prompt removed this in our runs.
Second, the system can hide a failure. When a memory kill or a process
limit hits the agent, the user gets no message. A kill inside a large
test run can go unnoticed. A kill that the agent can see is reported
correctly almost every time (73 of 74 runs). A child cgroup for the
tools kept the kernel from killing the agent.}

\subsection{Results across machines and agents}\label{sec:cross}

The results so far come mostly from one machine and one agent. To see
which of them depend on the machine, we repeated a core set of
experiments on M1 (2 vCPUs) and M2 (8 vCPUs, AMD). To see which depend
on the agent, we ran a small check with two other agents.

\emph{What stays the same.} The CPU breaking point is 0.75 core on all
three machines, because the quota limits the agent's cgroup and not the
machine. At 0.25 core, local time is 4.8 times longer on M1, 3.9 to 4.0
on M0 and 4.0 on M2, and wall time 2.6, 1.8 to 2.0 and 1.9 times. At
this quota, every limited run took longer than every run with no limit,
on all four sets of runs. The memory cliffs
are set by the task and sit at the same sizes (1152\,MB and 640\,MB).
Extra threads start to cost at two workers per vCPU everywhere.

\emph{What scales with the machine.} The process limit at which the
agent crashes is 12 on M1, 16 on M0 and 24 on M2. The kernel trace names
the cause, because it gives the name of every thread in the cgroup. The
agent's runtime (Bun with the JavaScriptCore engine) starts one worker
thread per vCPU and one garbage collection helper per vCPU minus one,
next to about eight other threads. Every thread counts against
\texttt{pids.max}. With no limit, the agent keeps 12 to 13 processes and
threads alive on M1, 16 to 17 on M0 and 24 to 26 on M2, or about 8 plus
2 per vCPU. It crashes almost always when the limit is at or below the lower of
these numbers. The exceptions are a limit of 10 on M1, where 3 of 5 runs
crashed, and the rare aborts above the edge. The kernel's peak counter
(\texttt{pids.peak}) is higher (15, 21 and 33), because of short-lived
threads at start-up. We found this rule in the first runs on M1 and M2
and then tested it with follow-up runs on both sides of the edge. The
second number that scales is the point where agents fill the machine: 8,
16 and 32 agents (Section~\ref{sec:rq4}).

\emph{Two other agents.} All results above are for Claude Code. As a
small check, we ran two other agents on the coding task \texttt{t3} on
M0, with no limit and at 0.75, 0.5 and 0.25 core, five runs each: the
open-source OpenHands~\cite{wang2025} (CLI 1.16.0, with Haiku) and Codex
(CLI 0.167.0, with its default model \texttt{gpt-6.2-sol}). We split
each run from the agent's own event log. All 40 runs solved the task
(Table~\ref{tab:agents}).

\begin{table}[t]
\caption{Three agents under a CPU quota on \texttt{t3} (M0, medians of 5
runs; Claude Code from set~1). $f$: local share with no limit. CPU time
and throttled time are from the cgroup counter.}
\label{tab:agents}
\resizebox{\columnwidth}{!}{%
\begin{tabular}{@{}lcccccc@{}}
\toprule
& & \multicolumn{3}{c}{Local slowdown at} & CPU time (s), & Throttled (s) \\
\cmidrule(lr){3-5}
Agent (model) & $f$ & 0.75 & 0.5 & 0.25 core & none $\to$ 0.25 & at 0.25 \\
\midrule
Claude Code (Opus) & 0.29 & 1.35 & 1.84 & 3.9 & 6.4 $\to$ 6.8 & 25.0 \\
Codex (\texttt{gpt-6.2-sol}) & 0.24 & 1.50 & 2.11 & 4.3 & 5.1 $\to$ 5.8 & 17.2 \\
OpenHands (Haiku) & 0.46 & 1.02 & 1.24 & 2.0 & 12.7 $\to$ 12.9 & 30.4 \\
\bottomrule
\end{tabular}}
\end{table}

The mechanism is the same for all three agents: the CPU time changes
little under the quota, and the throttled time grows.
Equation~\ref{eq:hidden} with the measured $s$ is within 5\% of the wall
slowdown for OpenHands and within 2 to 17\% for Codex, whose model
answered about 3\,s faster at 0.75 and 0.5 core. The numbers depend on
the agent. Codex behaves like Claude Code. Its local work is CPU work,
its breaking point is 0.75 core, and $s = 1/q$ predicts its local time
within 5 to 11\%, while the replay is too low by 18 to 24\%. OpenHands
spends more of a run on the machine (11\,s of start-up), and much of its
local time is not CPU work. Its cost becomes clear only at 0.25 core.
For it, $s = 1/q$ overstates local time by 31 to 98\%, and the replay is
within 3\%. Neither prediction is best for every agent.

\section{Discussion}\label{sec:discussion}

\subsection{Implications}\label{sec:implications}

Our results lead to advice for three groups of readers.

\emph{For anyone who measures agents.} Report local time next to wall
time, or run many more repetitions. A cost of 50\% on the machine
reaches the user as only 10 to 15\% on the small tasks and 9 to 37\% on
the real tasks, so tests that compare only wall time can call such a
setting free. Agents that spend more of a run on local
work~\cite{fan2025} have a larger $f$, so the same limit costs them
more.

\emph{For platform builders.} The numbers hold for the machines and
tasks we measured. Each comes with a way to find it for another setup.
\begin{enumerate}
\item \emph{Give each agent at least one CPU.} Our tasks run their
  tests on one core, and tests that run in parallel need more. For another task or agent, measure $f$ in a few runs with no
  limit. Equation~\ref{eq:hidden} with $s = 1/q$ then gives a quick
  estimate for a CPU quota. It is too high when the local work is not
  mostly CPU work, so check it with one run under the limit. Autoscalers
  that set limits from past use~\cite{rzadca2020} can use such an
  estimate.
\item \emph{Size memory from the project's test suite, not from the
  agent.} A run of the small coding task peaks at about 300\,MB for the
  whole cgroup, of which the agent process holds about 150\,MB. One
  test suite alone needed 810\,MB.
\item \emph{Set the process limit above the agent's peak number of
  processes and threads on the target machine.} One run with no limit
  measures it. A limit that is safe on 2 vCPUs (16) crashes the agent on
  8.
\item \emph{Keep the agent out of reach of the out-of-memory killer},
  with a child cgroup for the tools. It cost no time in our runs.
\item \emph{To pack agents on a machine, measure the CPU time per agent
  with the machine full.}
\end{enumerate}

\emph{For agent builders.} Tell the model when a tool was killed: the
agent program can see a killed child process, but the model
cannot~\cite{song2025}. Handle a failed thread start instead of
aborting. Expect small models to act on numbers in tool output: one
sentence in the prompt removed the extra work in our runs.

\subsection{Limitations and Threats to Validity}\label{sec:threats}

\textbf{One main agent.} Almost all runs use Claude Code, a
closed-source agent, and most use one model. The check with two other
agents covers one task and one kind of limit. The mechanisms (quota,
reclaim, kills) should carry over, because the kernel enforces them. The
local share $f$, the breaking points and the process-limit rule depend
on the agent.

\textbf{Narrow workload.} The real tasks are eleven Python issues from
one public benchmark, which the models may have seen in training. Most
runs are short, and the long session is one task only. The density
experiment uses identical agents on one task.

\textbf{Limits, not machine sizes.} We set platform sizes as cgroup
limits on VMs with 2 to 8 vCPUs, in one cloud. A VM with fewer vCPUs
also changes the thread pools of the agent's runtime. Our CPU results
are therefore for a quota, not for a smaller machine.

\textbf{Unexplained causes.} We did not test whether hardware threads or
kernel locks~\cite{anjali2025} cause the extra CPU time per agent on a
full machine. The cause of the extra work after a printed run time is
also not established, and the two out-of-memory fixes were tested on one
task.

\textbf{Measurement and statistics.} Local time is a lower bound,
because work that runs while the model answers counts as model time
(0.25\% of local time in the median run). Set~1 has five runs per
setting, which is too few for a non-parametric 95\% interval of the
median~\cite{hoefler2015}, so our bootstrap intervals may cover less. A
breaking point also depends on the steps that we chose, and we did not
correct the 42 breaking points for their number. The main claims were
tested again with 10 to 15 runs in set~2 and on two other machines.

Despite these limits, the main result appears in every set of runs and
for all three agents: a CPU quota adds waiting and not work, and the
model wait dilutes its cost for the user.

\section{Conclusion and Future Work}

An AI coding agent waits for its model most of the time. This dilutes
the machine's cost but does not remove it. In 2,199 runs on four VMs,
only a fraction $f$ of a cost on the machine reaches the user, as
Amdahl's law predicts. Kernel traces show that a CPU quota adds waiting
rather than work, so a simple formula predicts its cost. A replay of the
resource use of runs with no limit also covers disk limits, and predicts
the wall time within a median 6.9\% on 89 held-out settings. Each limit
has a breaking point and one of three shapes, and the mechanisms are the
same on every machine. Limits also change what the agent does. A small
model does extra work when it sees a slow time, and the kernel can kill
the agent without anyone being told, which a separate cgroup for the
tools prevented. In a small check with two other agents, the mechanism
held, and the better prediction depended on the agent.

\emph{Future work.} Three steps follow from the limits of this study.
First, we will repeat all limits, not only the CPU quota, with other
agents and with longer tasks in other languages. Second, we will look
for the two causes that we could not explain: why each agent needs more
CPU time on a full machine, and why the cgroup stays at its memory limit
after a kill. A VM with one thread per core and a closer look at the
kernel traces can answer these. Third, we will test whether the results
hold in sandboxes such as Firecracker and gVisor, and with mixed tasks
that arrive over a long time.

\section*{Data Availability}
The collector, the analysis scripts, the run records and the kernel
traces are available online.\footnote{\url{https://zenodo.org/records/24490509}}

\section*{Use of AI Tools}
We used an AI coding assistant (Claude Code) to help write the scripts,
edit the text and prepare the figures. The authors designed the study,
checked all results, and take full responsibility for the content.

\end{document}